\documentclass[12pt,letterpaper]{article}
\usepackage[margin=1.25in,includefoot]{geometry}
\usepackage[T1]{fontenc}\usepackage[english]{babel}\lefthyphenmin=2\righthyphenmin=3
\usepackage{lmodern,microtype,amsmath,amssymb,amsthm,booktabs,array,float,setspace,graphicx}
\usepackage[hidelinks]{hyperref}
\newtheorem{theorem}{Theorem}
\newtheorem{lemma}{Lemma}
\newtheorem{proposition}{Proposition}
\newtheorem{corollary}{Corollary}
\newcommand{\TTC}{\operatorname{TTC}}
\newcommand{\QTTC}{\mathrm{Q\text{-}TTC}}
\newcommand{\calE}{\mathcal E}
\newcommand{\calU}{\mathcal U}
\newcommand{\calD}{\mathcal D}
\newcommand{\calM}{\mathcal M}

\title{\vspace{-2ex}\textbf{Preference Domains for Top Trading\\ Cycles with Limited Externalities}}

\author{Pengbo Wang\\Sun Yat-sen University}\date{December 2026}
\begin{document}
\maketitle\vspace{-2em}
\begin{abstract}

Owners may care which house they receive and who receives theirs. We study individually rational, strategy-proof exchange on product extensions of the full egocentric domain (house rankings independent of recipients) with unique menu favorites. For pair efficiency, the greatest domain consists of compatible preferences: on every attainable menu their favorite allotment delivers the house selected by their ranking of bilateral trades and the endowment. The unique rule, canonical TTC, uses these rankings and is pairwise stable. With common relabeling-invariant strict extensions of the full strict egocentric base, Pareto efficiency admits a greatest domain through five owners and exactly two incomparable maximal domains thereafter. Pooling them enables a six-owner Pareto improvement through opposite trade reversals. For owner-specific, strict, within-owner relabeling-invariant extensions of that base, compatibility and exclusion of three forbidden patterns assigning distinct owners to reversal roles on three, four or six active owners characterize Pareto admissibility. Canonical TTC remains unique.

\end{abstract}

\section{Introduction}

An owner who lends her apartment in exchange for another may care about who stays in her home as well as where she stays. The usual top trading cycles rule (TTC) takes account of which homes participants want to occupy, but not necessarily of their preferences over the people who will occupy their own homes. Can a housing exchange accommodate both kinds of concern while preserving the right to keep one's home, truthful reporting, and efficient trade?

This question has a natural limit. In the housing market with limited externalities introduced by Klaus and Meo (2023), an agent evaluates a trade by the house she receives and the recipient of her own house. Klaus (2025, Theorem 3 in Appendix A) shows that TTC is characterized by individual rationality, strategy-proofness and pair efficiency on the egocentric domain, where the ordering of different houses is independent of the recipient of the endowment. Her Theorem 2 establishes an impossibility on a broader domain, and Open Problem 1 (p.~17) asks how far preferences can be extended. We retain the entire ordinary egocentric domain. The question is which additional preferences can be admitted without weakening the guarantees or restricting ordinary house rankings.

There are two reasons to distinguish the efficiency requirements in this question. First, when two owners exchange their assigned houses, the owner whose endowment changes hands may be a third participant. A swap that both participants welcome need not be an improvement for that third owner. Pair efficiency rules out a swap that strictly benefits both participants without harming any other owner; pairwise stability rules out a mutually beneficial swap irrespective of those external effects. Second, even if no two people want to swap, several owners may jointly prefer to reorganize the entire assignment. Pareto efficiency rules out this latter possibility as well. The two-sided nature of a trade therefore matters both for the individual incentive problem and for the difference between a bilateral and a market-wide welfare comparison.

Our first finding is that pair efficiency admits a single greatest product domain. The key is the set of trades a person can actually obtain, rather than all imaginable combinations of houses and recipients. Holding the other reports fixed in TTC determines a menu of attainable houses. In our setting the menu also determines who receives the focal owner's endowment for each available house. Whenever a trade gives her endowment to another owner, the menu also contains the bilateral trade with that owner. Consequently, some preferences over recipients can change the ranking of individual trades without changing the house chosen from any attainable menu.

Consider three owners. If the second owner points to the first owner's house and the third points to the second owner's house, the first owner can close a cycle by choosing either of the other two houses. Choosing the second produces a bilateral exchange; choosing the third creates a longer cycle. In both cases the second owner receives the first owner's endowment. If the third owner instead points directly to the first, choosing the third now gives the first owner's house to the third owner. Thus the first owner's options depend on the other reports, even though her own ranking of received houses has not changed. The recipient of her endowment is determined by the path through which she trades.

This observation explains why full egocentricity is stronger than necessary. An owner might welcome the third owner's house when the second owner receives hers, while preferring to stay in her own house if the third owner would receive it. The former trade, however, can be offered only alongside the bilateral trade with the second owner. If she prefers this bilateral trade, the attractive longer trade does not change her choice. The formal menu characterization identifies all such restrictions on which complete trades can appear together, rather than comparing all pairs of conceivable trades.

The admissibility test is exact: on each such menu, the best available allotment must deliver the same house that the owner's ordering of bilateral trades and keeping her endowment would select. Among extensions of the full egocentric domain with a unique favorite on every menu, an individually rational, strategy-proof and pair-efficient rule exists exactly when every allowed preference satisfies this condition. We call such preferences compatible. The rule is unique: it runs TTC on the induced house rankings, and it is also pairwise stable. Adding even one incompatible type makes the three axioms incompatible; testing menus with at most four non-endowment houses is sufficient, irrespective of market size. The necessity argument has a simple incentive interpretation. If a change in another owner's pointing decision changes which house the exceptional type selects, the other owner may induce or prevent her own trade through a false report. Strategy-proofness links choices across otherwise different menus.

The argument is stronger than checking the existing TTC algorithm for manipulability. We first use the axioms to recover ordinary TTC on the egocentric base and pin down the complete allotment that any candidate rule must give a trader reporting a new type while the other reports are ordinary. We then vary other owners' reports one at a time, changing the recipient associated with one attainable house while leaving the other menu alternatives intact. Strategy-proofness forces the choice of house to remain consistent across these menus. A further uniqueness argument determines the whole allocation even when several owners report new types.

Full Pareto efficiency gives a strikingly different answer. On common, relabeling-invariant strict extensions of the full strict egocentric base, the greatest admissible domain exists up to five participants. From six onward there are instead exactly two incomparable maximal domains. Each permits one direction of local reversal of a trade, and the two permissions can be harmless separately. If they coexist, a six-person cycle can be rearranged to make every involved participant strictly better off even though no mutually profitable bilateral swap exists. The mechanism is unchanged. The difference lies in which recipient-sensitive types can safely be admitted together.

To see the welfare issue, suppose that an owner's current trade brings her one person's house and gives her endowment to another person. An alternative assignment might reverse both relationships, so that the former recipient becomes the owner of the house she receives and the former supplier receives her endowment. Alternatively, it might reverse only one relationship while reconnecting the other side of the trade to a different person. An owner can favor such a change even if the new received house ranks lower in her induced house ranking. Compatibility restricts choices on attainable menus, but the old and new trades involved in these reversals cannot be obtained from the same menu in the relevant comparison.

If the common domain includes a preference that favors reversing both sides, three appropriately relabeled copies of that preference suffice to make a three-person cycle inefficient. After excluding these two-sided reversals, a different obstruction remains: owners on alternating sides of a cycle can favor opposite one-sided reversals. Each reversed relationship then has two owners who can gain from it, but their improvements must be coordinated with the other changes in the assignment. A four-person cycle cannot realize these changes without additional houses outside the cycle; at least six owners must still be in the market, including the four on the cycle. This is why the restriction on the direction of reversal first becomes binding at six. It is a restriction on the common domain offered to all owners, rather than a ranking condition that can be checked separately for each owner in the way menu compatibility can.

The distinction also matters when owners need not have the same permissible types. We characterize every owner-specific, within-owner relabeling-invariant strict product domain containing the entire strict egocentric base. Three patterns of distinct owners who can gain from reversing trade directions are precisely what make an otherwise compatible domain fail Pareto efficiency. Three owners may favor a reversal of both sides of their old trades; a four-owner improvement can combine one such role with two opposite single-direction roles; and a six-owner improvement can combine two roles of each single direction. Hence a type that must be excluded from any feasible common domain can sometimes be admitted safely for particular owners. These classifications identify how a designer can accommodate different forms of recipient concern without changing the underlying exchange algorithm.

The relevant permissions are tied to owner identities. An owner eligible for several roles cannot fill two positions in a reassignment. The additional participants in the four- and six-person obstructions can use ordinary egocentric reports, so no further restriction on their domains is needed. The conditions on the exceptional types must nevertheless ensure enough houses are available for the comparison to be relevant. This separates the number of role owners from the size of the active set.

Already with three owners, the largest common Pareto-efficient domain must exclude certain compatible preferences from every owner's domain, whereas an owner-specific product may admit them for two owners and exclude them at the third. The admissible set of report profiles is strictly larger. Our counts for small markets show that types preferring to keep their endowment dominate the totals at four and five owners, while the Pareto restrictions still exclude a substantial share of types that prefer to trade.

\paragraph{Related literature.}

The housing market introduced by Shapley and Scarf (1974) provides a simple model of exchange without money. Every agent owns one object and may trade it for another. The top trading cycles rule (TTC), attributed to David Gale, implements the unique strong core allocation under strict preferences (Roth and Postlewaite, 1977). It is also strategy-proof (Roth, 1982). Ma (1994) characterizes the rule using individual rationality, Pareto efficiency and strategy-proofness. Ekici (2024) strengthens this characterization by replacing Pareto efficiency with pair efficiency, the requirement that the outcome admit no mutually beneficial bilateral swap.

Klaus and Meo (2023) introduce the demand--supply allotment environment and analyze its core. Their strong-core concepts and existence results concern blocking relative to coalitional arrangements, not our ordinary global Pareto comparison on complete allotments. Hong and Park (2022) consider richer externalities through entire trading cycles and characterize TTC for egocentric preferences; their results are discussed in Klaus (2025, Section 4.2 and Appendix A). Our analysis stays in the limited allotment environment and expands beyond egocentric preferences. Fonseca-Mairena and Triossi (2022) study dominant-strategy and Nash implementation in more general allocation problems with externalities. Their impossibility result for efficiency and alpha-individual rationality applies under different domain and efficiency notions.

On ordinary house-only domains, Ekici and Sethuraman (2024) give a short proof of Ekici's pair-efficiency characterization. Goel and Tamura (2026, Theorems 1 and 2) characterize house-only domains on which the TTC characterizations hold using a top-two richness condition. Their Remark 1 (pp.~21--22) also treats a heterogeneous house-only extension of the Pareto-efficiency characterization and explains why pair efficiency can fail to characterize TTC when that base is restricted. They restrict the ordinary house rankings and study when other rules become possible. Here all ordinary egocentric reports remain available; the question is which additional preference types with recipient effects can be admitted at all. Our uniqueness argument adapts the conflict-cycle proof in Klaus (2025) after using an induction to pin down every exceptional agent's complete allotment. The house-menu calculation of Gonczarowski, Heffetz and Thomas (2023, revised 2026) is also an essential predecessor; the additional object here is the exact family of recipient-enriched menus and its role in domain maximality.

Section 2 sets up the model. Section 3 introduces rooted menus, states the bilateral-efficiency characterization and gives the finite compatibility test; Appendices A--C prove the characterization. Sections 4 and 5 characterize the common and owner-specific Pareto domains, respectively. Section 6 quantifies the domains and reports computational checks, and Section 7 concludes.

\section{The housing market with limited externalities}
Let $N=\{1,\dots,n\}$, $n\ge2$, be the set of agents, and let $H=\{h_1,\dots,h_n\}$ be the set of distinct houses. Agent $i$ owns $h_i$. An allocation $a$ is a bijection from $N$ to $H$: $a_i$ denotes the house received by $i$ and $a^{-1}(h_i)$ denotes the recipient of her endowment. We use the allotment preference model of Klaus (2025). Agent $i$ has a complete and transitive preference relation $\succeq_i$ on the feasible allotments
\[
 X_i=\{O_i\}\ \cup\ \{(h_x,j):\ x,j\in N\setminus\{i\}\},
 \qquad O_i=(h_i,i).
\]
The feasible non-endowment pairs allow $x=j$ (a bilateral trade) and $x\ne j$ (part of a longer trading cycle). The agent evaluates an allocation $a$ according to its allotment $a[i]=(a_i,a^{-1}(h_i))$. This pair, rather than the whole allocation, is her object of preference. Her strict preference and indifference are denoted by $\succ_i$ and $\sim_i$.

An allotment preference is \emph{egocentric} if there exists a strict order over houses such that whenever one house ranks above another, every allotment receiving the first is strictly preferred to every allotment receiving the second. For allotments with the same received house the ordering over recipients can be arbitrary, including ties. Denote the domain of such preferences of agent $i$ by $\calE_i$. In particular, all ordinary strict house rankings are represented, with arbitrary recipient preferences, and all strict demand-lexicographic types are included. A demand-lexicographic preference compares allotments first by received house and then by a fixed recipient order. The domain of all strict egocentric allotment preferences is denoted $\calE_i^{\mathrm{str}}$.

A deterministic rule $f$ assigns an allocation to every preference profile in a product domain $\prod_{i\in N}\calD_i$. We begin with four properties.

\begin{itemize}
\item \textit{Individual rationality}: $f(\succeq)[i]\succeq_i O_i$ for every agent and profile.
\item \textit{Strategy-proofness}: for all profiles $\succeq$, all $i$, and all reports $\succeq_i'\in\calD_i$, the truthful allotment $f(\succeq)[i]$ is weakly preferred under $\succeq_i$ to $f(\succeq_i',\succeq_{-i})[i]$.
\item \textit{Pair efficiency}: there is no swap of the houses currently assigned to two agents that strictly benefits both swapping agents and weakly benefits every other agent. The allotments of the others, including their supply recipients, are evaluated after the swap.
\item \textit{Pairwise stability}: there is no swap of assigned houses that strictly benefits both swapping agents, irrespective of its effect on any other agent.
\end{itemize}
Following Klaus (2025, Definitions 4 and 6), both pair efficiency and pairwise stability concern exchanging assigned houses, distinct from blocking via initial endowments. Pairwise stability implies pair efficiency, but the reverse may fail when supply recipients matter. Pareto efficiency means that no allocation weakly benefits every agent and strictly benefits at least one. It implies pair efficiency.

Given strict rankings $(q_i)_{i\in N}$ over houses, classical TTC proceeds in rounds. Each remaining agent points to the owner of her highest-ranked remaining house. Each directed cycle trades: every agent on the cycle receives the indicated owner's house, and all the cycle's agents and houses are removed. The process repeats until none remain. On $\prod_i\calE_i$ we refer to the rule obtained by applying this algorithm to the associated strict house rankings as the \emph{ordinary TTC rule}.

A summary of the notation used in the model, menu characterization and welfare results appears in Appendix~\ref{app:notation}.

\section{Rooted menus and the maximum domain}
\subsection{Rooted menus}
Fix an agent $i$. A rooted menu consists of a set $S\subseteq N\setminus\{i\}$ and a map $r:S\to S$ satisfying $r(r(x))=r(x)$ for every $x\in S$. Thus $r$ partitions $S$ into blocks, each with a designated root belonging to the block. The menu is
\begin{equation}
 \calM_i(S,r)=\{O_i\}\ \cup\ \{(h_x,r(x)):x\in S\}.
 \label{eq:menu}
\end{equation}
It includes one possible allotment for each available non-endowment house. A root $y=r(x)$ is itself available as a bilateral trade $(h_y,y)$. For $S=\varnothing$, the menu is $\{O_i\}$.

\begin{figure}[H]
 \centering
 \includegraphics[width=\linewidth]{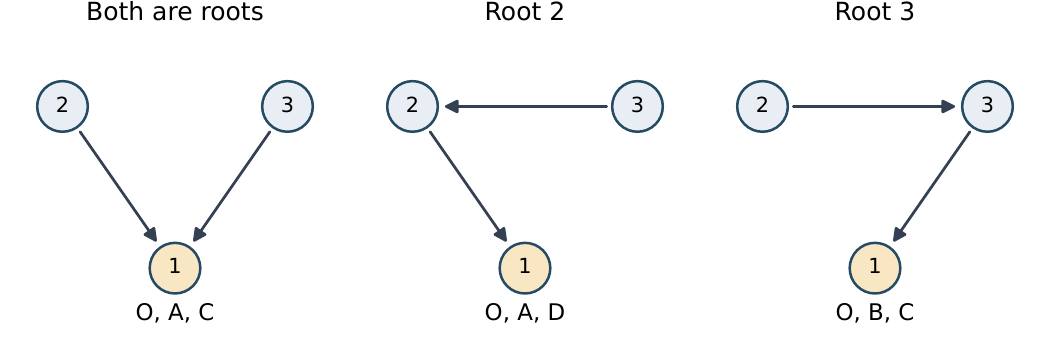}
 \caption{The three rooted menus containing both non-endowment houses for agent 1. Arrows indicate other agents' favorite remaining houses (identified by owner). Agent 1 has not yet pointed. Besides these menus, retaining the endowment alone or with either single bilateral trade is possible.}
 \label{fig:three}
\end{figure}

\paragraph{A three-agent illustration.} With three agents, the rooted menus containing both non-endowment houses are illustrated in Figure~\ref{fig:three}. Let agent 1 denote by $A=(h_2,2)$ the bilateral trade with agent 2, by $B=(h_2,3)$ the trade receiving house 2 and giving her own house to agent 3, by $C=(h_3,3)$ the bilateral trade with agent 3, and by $D=(h_3,2)$ the remaining trade allotment. Denote retaining her endowment by $O$. The strict preference
\[
 A\succ D\succ B\succ O\succ C
\]
is not egocentric: receiving house 3 is better than retaining the endowment if agent 2 receives house 1, and worse if agent 3 receives it. Nevertheless, any menu containing $D$ also contains $A$, so $D$ is never selected. On every rooted menu the preferred received house is therefore determined by the bilateral ranking $A\succ O\succ C$, corresponding to $h_2\succ h_1\succ h_3$.

The following lemma shows that the rooted menus just described are precisely the menus of complete allotments generated by TTC.

\begin{samepage}
\begin{lemma}[Complete individual TTC menus]\label{lem:menu}
Fix strict house rankings of all agents other than $i$. As $i$ varies her strict house report, the set of attainable allotments in TTC is a rooted menu $\calM_i(S,r)$. Moreover, for every report $q_i$, TTC gives $i$ the allotment whose received house is her highest-ranked house in $\{h_i\}\cup\{h_x:x\in S\}$. Conversely, every rooted menu is attained for some strict rankings of the other agents.
\end{lemma}
\end{samepage}
\begin{proof}
Run the following auxiliary cycle deletion procedure using only other agents' rankings. Agent $i$ initially has no outgoing edge. Delete all directed cycles of the other agents, update their favorite remaining houses and repeat until there are no such cycles. The procedure is the house-menu calculation of Gonczarowski, Heffetz and Thomas (2023, revised 2026, Description 2 and Theorem 4.1, pp.~14--15), specialized to the housing market.

In the final directed graph, each remaining agent other than $i$ has exactly one outgoing edge, and every outgoing path ends at $i$. Let $S$ be the set of those agents and define $r(x)$ as the last other agent on the directed path from $x$ to $i$. Then $r(r(x))=r(x)$: the path from a root goes directly to agent $i$.

Any path that reaches $i$ in an earlier round of the auxiliary procedure persists to the final graph. Its vertices cannot belong to a directed cycle disjoint from $i$, and an edge pointing to a surviving house remains the preferred remaining edge. Thus the path is never removed or changed. In actual TTC, in every round prior to the round in which $i$ trades, the removed cycles coincide with those of the auxiliary procedure, since they do not depend on $i$'s outgoing edge. If $i$'s cycle closes by pointing to $x\ne i$, the path from $x$ to $i$ must persist in the final graph. Consequently $x\in S$, and the last vertex $r(x)$ receives $h_i$. If $i$ points to herself then her allotment is $O_i$. Every house that survives in the final auxiliary graph is available at the actual round in which $i$ trades. By the path argument, the house $i$ receives belongs to that set. Since she points to her favorite house among all houses present in that round, it is also her favorite among the final surviving houses. Conversely, placing a surviving house first attains its corresponding allotment; placing $h_i$ first attains $O_i$. This proves the first two claims.

To realize any specified $(S,r)$, let all agents outside $S\cup\{i\}$ rank their own house first. Let each root $y$ rank $h_i$ first, and each nonroot $x$ rank $h_{r(x)}$ first. All remaining rankings can be completed strictly. The auxiliary procedure removes precisely the outside agents. Every path within $S$ reaches $i$ through the designated root, giving exactly the claimed menu.
\end{proof}

\begin{figure}[H]
 \centering
 \includegraphics[width=.88\linewidth]{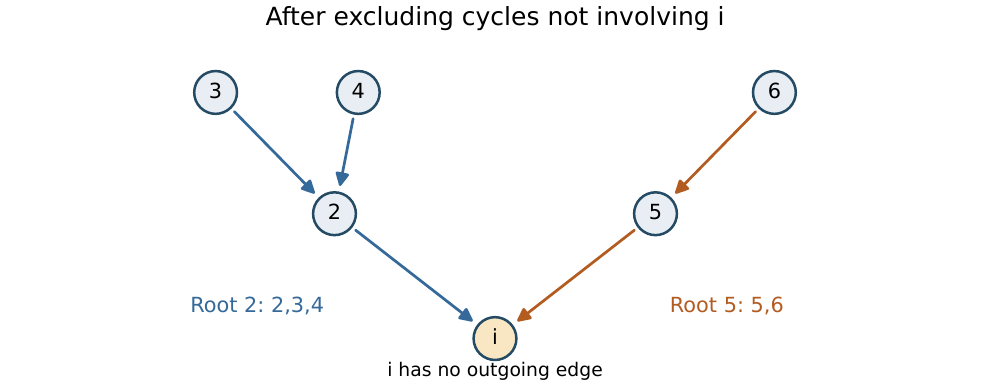}
 \caption{A final auxiliary graph. Houses 2, 3 and 4 form the block rooted at 2; houses 5 and 6 form the block rooted at 5. If $i$ chooses $h_3$ or $h_4$, agent 2 receives $h_i$; if she chooses $h_6$, agent 5 receives it.}
 \label{fig:roots}
\end{figure}

The lemma identifies all attainable allotments independently of the focal report. Its new implication is geometric: the class of menus recording both consumption and supply recipients consists precisely of the idempotent-root maps in \eqref{eq:menu}. No actual TTC menu contains arbitrary combinations of recipients across received houses.

\subsection{The canonical ranking and the compatible domain}
Let $\calU_i$ consist of all complete and transitive preferences on $X_i$ such that every rooted menu has a unique best allotment. This ambient class contains every strict preference on $X_i$, and every egocentric preference (whether or not its recipient ranking has ties). The latter inclusion follows because egocentric house rankings are strict and each house appears at most once on a rooted menu. In particular, the bilateral allotment $B_i(x)=(h_x,x)$ for $x\ne i$ cannot tie with $O_i$, because the two-element menu $\{O_i,B_i(x)\}$ has a unique best element. Similarly, two bilateral allotments ranked above $O_i$ cannot tie, since they can occur as distinct roots in the same menu.

For $\succeq_i\in\calU_i$, define a canonical strict house ranking $q_i(\succeq_i)$ by ranking the bilateral allotments and $O_i$ according to $\succeq_i$, identifying $B_i(x)$ with $h_x$ and $O_i$ with $h_i$. Resolve any ties below $O_i$ by a fixed order. Such ties never affect the canonical choice from a rooted menu or the resulting TTC outcome, since the endowment is always available until the agent trades and she never points below it.

Define $\calD_i^*$ to consist of exactly those preferences in $\calU_i$ for which, for every rooted menu $\calM_i(S,r)$,
\begin{equation}
 \begin{aligned}
 &\text{Received house of the unique best allotment}\\
 &\qquad =\text{$q_i$-best house in }\{h_i\}\cup\{h_x:x\in S\}.
 \end{aligned}
 \label{eq:compat}
\end{equation}
Call these preferences \emph{root-menu-compatible}. They need not be egocentric because only maximizers of menus must agree with the canonical ranking. For a profile of compatible preferences define canonical TTC, denoted $\QTTC$, by
\[
 \QTTC(\succeq)=\TTC(q_1(\succeq_1),\ldots,q_n(\succeq_n)).
\]
This rule uses only the canonical strict rankings but selects a complete allocation and hence a supply recipient for each agent.

\begin{theorem}[Maximum domain and unique rule]\label{thm:max}
For any $n\ge2$, consider product domains satisfying $\calE_i\subseteq\calD_i\subseteq\calU_i$ for every $i$. An individually rational, strategy-proof and pair-efficient rule exists on $\prod_i\calD_i$ if and only if $\calD_i\subseteq\calD_i^*$ for every $i$. On every such admissible domain, this rule is unique and equals $\QTTC$. It is also pairwise stable.

Consequently $\prod_i\calD_i^*$ is the maximum product domain within this class for either the pair-efficiency or the pairwise-stability characterization.
\end{theorem}

\paragraph{Proof idea.} Appendix A establishes the axioms for $\QTTC$ using Lemma~\ref{lem:menu} and compatibility, and proves base uniqueness through a conflict-cycle lemma. Holding the other reports egocentric, strategy-proofness for the focal agent's available ordinary reports, including arbitrary secondary recipient rankings, first restricts her allotment to the rooted menu; strategy-proofness for her new report then selects its unique favorite. Varying nonroot reports one at a time changes only one menu option; in this construction, the changed nonroot trades if and only if the focal agent chooses her house, so a change in the selected house would let her manipulate whether she trades (Appendix B, illustrated in Section~\ref{sec:rootchange} and Figure~\ref{fig:migration}). Finally, Appendix C uses induction on the number of exceptional reports to fix their complete allotments and the conflict-cycle lemma to fix the remaining assignments.

\begin{corollary}[Strict-only version]\label{cor:strict}
Theorem~\ref{thm:max} also holds with domains consisting solely of strict allotment preferences and containing every strict egocentric preference $\calE_i^{\mathrm{str}}$. The maximum in that ambient class is $\calD_i^*\cap\{\text{strict preferences on }X_i\}$.
\end{corollary}

The proof of the strict-only version is given at the end of Appendix C.

\subsection{A short test for compatibility}
\begin{proposition}\label{prop:local}
Membership in $\calD_i^*$, for a preference in $\calU_i$, is equivalent to satisfying \eqref{eq:compat} on all rooted menus containing at most four non-endowment houses.
\end{proposition}
\begin{proof}
Suppose some menu violates \eqref{eq:compat}. Let $h_x$ denote the received house of the canonical best option and $h_y$ the received house of the actual unique best allotment (either might be $h_i$). They differ. Restrict the original menu to the labels $x,y$ other than $i$ and their roots, keeping the endowment. The retained subset of $S$ is closed under $r$, so this is again a rooted menu, with at most four non-endowment houses. Both compared allotments remain; the canonical top house and the actual unique best allotment are unchanged. The restricted menu still violates compatibility.
\end{proof}

For strict preferences, the unique-top ambient condition is automatic. The proposition therefore gives a polynomial-size test, using all subsets of size at most four and their finitely many idempotent maps, without enumeration of complete preference profiles. The bound of four is a sufficient test size; we do not establish that it is minimal. For weak preferences, the statement is conditional on membership in $\calU_i$.

\section{When can the rule also be Pareto efficient?}\label{sec:pe}
Pairwise stability tests a swap between two agents. A Pareto improvement may instead reassign a whole cycle and change both sides of several trades. The bilateral test still pins down the mechanism: Pareto efficiency implies pair efficiency, so by the strict version of Theorem~\ref{thm:max} (Corollary~\ref{cor:strict}), only compatible types may be admitted and the rule must be $\QTTC$. What remains is a question about the types that can safely be admitted \emph{together}.

Fix $n$ and restrict attention in this section to strict preferences. A product domain is \emph{common and relabeling-invariant} if every permutation of agent labels, applied also to the ownership labels of houses, maps each agent's admissible set onto the image agent's admissible set, including within-owner relabelings when an agent is fixed. Agents independently report their types; the domain must contain all strict egocentric types. Inclusion is componentwise. A \emph{greatest} feasible domain contains every other feasible domain; a \emph{maximal} one has no strictly larger feasible extension in this class.

\paragraph{What can make a worse house attractive?}
For agent $i$, abbreviate $(h_x,y)$ by $(x,y)$ and write $x\succ_q y$ if her canonical ranking prefers $h_x$ to $h_y$. Draw a pointing arrow from an agent to the owner of the house she receives, opposite to the physical flow of houses. At $(x,y)$ the arrows incident to $i$ are $y\to i\to x$. Suppose $x$ is her favorite remaining house. If she welcomes a switch to a worse house, which of those arrows must the new allocation reverse?

In each comparison below the specified labels are external to $i$. We write $x\succ_q y,z,i$ to mean that $x$ ranks above each of $y,z,i$.
\begin{description}
\item[Double reversal.] For distinct $x,y$, we have $x\succ_q y,i$ and $(y,x)\succ_i(x,y)$. Both incident arrows reverse.
\item[Active outgoing reversal.] For distinct $x,y,z$, we have $x\succ_q y,z,i$ and $(z,x)\succ_i(x,y)$. Only the old outgoing arrow reverses: $x$ now receives $i$'s house.
\item[Active incoming reversal.] For distinct $x,y,w$, we have $x\succ_q y,w,i$ and $(y,w)\succ_i(x,y)$. Only the old incoming arrow reverses: $i$ now receives $y$'s house.
\end{description}
In the last two definitions, \emph{active} also requires that at least five non-endowment houses, counting $h_x$, rank weakly below $h_x$ in $q$. Equivalently, six agents can be selected including $i$ and the specified labels such that $x$ is her canonical top among their houses. No such rank requirement is needed for a double reversal: three agents suffice to realize it. In the absence of double reversals, the argument in Section~\ref{sec:suff} shows why six remaining agents are necessary.

For a representative owner, let $\mathcal D_0$ be the set of strict compatible types without a double reversal. Write
\[
\begin{aligned}
 \mathcal D_{\rm out}&=\{t\in\mathcal D_0:t\text{ has no active incoming reversal}\},\\
 \mathcal D_{\rm in} &=\{t\in\mathcal D_0:t\text{ has no active outgoing reversal}\}.
\end{aligned}
\]
The subscript names the sole \emph{permitted} active direction. We use a common type set also to denote the product of its relabelings.

\begin{theorem}[The Pareto domains]\label{thm:pareto}
Fix $n\ge 2$. A common relabeling-invariant product domain of strict allotment preferences containing all strict egocentric types admits an individually rational, strategy-proof and Pareto-efficient deterministic rule if and only if it is contained in $\mathcal D_{\rm out}$ or it is contained in $\mathcal D_{\rm in}$. The rule is unique and equals $\QTTC$.
\begin{enumerate}
\item If $2\le n\le5$, there is one greatest domain: $\mathcal D_{\rm out}=\mathcal D_{\rm in}=\mathcal D_0$.
\item If $n\ge6$, there are exactly two maximal domains: $\mathcal D_{\rm out}$ and $\mathcal D_{\rm in}$. They are incomparable; no greatest domain exists.
\end{enumerate}
\end{theorem}

The choice of direction is imposed on the \emph{entire product}. Allowing each agent to choose either kind of type from their union does not work. Whatever happens to one person's outgoing arrow also happens to another's incoming arrow. Once enough agents can trade, a change attractive at one end can be matched with a different change attractive at the other. A second rule cannot rescue the union: even pair efficiency has already selected the rule uniquely.

\subsection{Two trading cycles that impose the restrictions}\label{sec:witness}
\paragraph{Three agents: one type is enough.}
If the domain includes a double reversal, place three relabeled copies around a cycle. For each active agent let $x$ be her successor and $y$ her predecessor. Outside agents rank keeping their own house first and have strict egocentric types. Among active houses each agent's favorite is her successor's. If someone initially points outside, outsiders exit on self-cycles; the only cycle involving active agents that can trade before this happens is already the prescribed three-cycle. Thus $\QTTC$ delivers $(x,y)$ to each active agent. Reversing the three-cycle gives each $(y,x)$, strictly better. The outsiders' allotments do not change. In the example of Figure~\ref{fig:three} the three agents cyclically relabel the ranking $A\succ D\succ B\succ O\succ C$: each trades her local $B$ for her local $D$.

\begin{figure}[H]
\centering
\includegraphics[width=.88\linewidth]{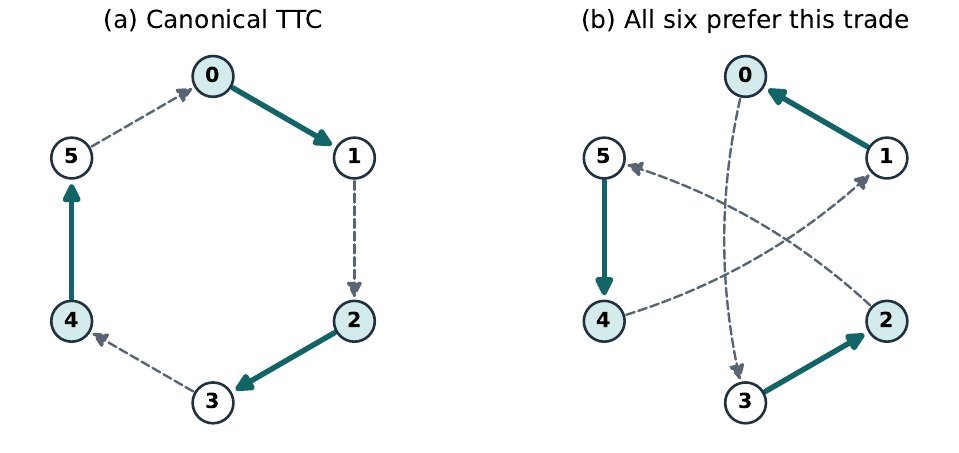}
\caption{Why two one-sided reversals cannot be pooled. An arrow points to the owner of the house received; a node's predecessor receives its endowment. Labels stay fixed across panels. Shaded nodes have outgoing reversals; unshaded nodes have incoming reversals. The three thick edges reverse; thin edges reconnect them. At node 0 the allotment changes from $(1,5)$ to $(3,1)$ (outgoing reversal); at node 1 it changes from $(2,0)$ to $(0,4)$ (incoming reversal).}\label{fig:six}
\end{figure}

\paragraph{Six agents: the two individually admissible directions cannot coexist in a common domain.}
Suppose the common set includes both a type with an active outgoing reversal and one with an active incoming reversal (possibly the same type). Label six agents $0,\ldots,5$ modulo six. The two allocations in Figure~\ref{fig:six} are written in pointing-cycle notation (each owner receives the next owner's house):
\[
 a=(0\,1\,2\,3\,4\,5),\qquad b=(0\,3\,2\,5\,4\,1).
\]
For even $i$, the old and new allotments are $(i+1,i-1)$ and $(i+3,i+1)$: give this agent the outgoing-reversal type. For odd $i$, they are $(i+1,i-1)$ and $(i-1,i-3)$: give her the incoming-reversal type. In each copy three external labels are prescribed. The activity condition provides two more houses ranked below the old received house, so the other two active agents can be assigned those labels. Independent relabeling of \emph{reports} is legitimate on the common product domain. As before, outsiders who rank their endowments first exit, and $\QTTC$ executes $a$. Under $b$ all six improve and outsiders keep both sides of their trades. Thus a feasible domain cannot contain both active directions.

\subsection{Ruling out other obstructions}\label{sec:suff}
It remains to rule out \emph{every} Pareto improvement when double reversals and one of the two active directions are unavailable. Rooted menus supply the local test; the permutation structure propagates that test around a cycle.

\begin{lemma}[Local reversal at the earliest changed round]\label{lem:earliest}
Suppose all preferences are strict and compatible, and $b$ Pareto dominates $a=\QTTC$. Let $R$ be the remaining set at the earliest TTC round in which a departing owner changes her received house. The alternative $b$ reallocates the houses of $R$ within $R$. For each such changed owner $i$, the old receipt is her canonical top in $R$; neither allotment is the endowment or a bilateral trade; and, writing $a[i]=(x,y)$ and $b[i]=(z,w)$ with $x\ne z$, either $w=x$ with $y\ne x$ or $z=y$ with $w\ne y$. In particular, at least one old incident arrow reverses.
\end{lemma}
\begin{proof}
\textit{Unaffected earlier rounds.}
Suppose $b$ Pareto dominates $a=\QTTC$. At least one agent receives a different house. Take the earliest TTC round in which such an agent exits, and let $R$ be the agents present at its start. Earlier cycles retain their assignments in $b$. The houses received by those earlier agents are precisely the set of houses they own, so their supply recipients are unchanged as well. Consequently $b$ reallocates the houses of $R$ entirely inside $R$. For every agent $i$ leaving in this round whose received house changes, her old house is her strict canonical favorite in $R$, and $b[i]\succ_i a[i]$. The new allotment cannot be $O_i$, by strictness and individual rationality. The old one cannot be $O_i$ either: a rooted menu containing the new option and its bilateral root together with $O_i$ would select $O_i$ by compatibility.

\textit{Two allotments on one menu.}
Write $a[i]=(x,y)$ and $b[i]=(z,w)$, with $x\ne z$. For both to be present, a root map must satisfy
\[
 r(x)=y,\qquad r(y)=y,\qquad r(z)=w,\qquad r(w)=w .
\]
If these assignments agree wherever their arguments coincide, they give an idempotent map on $\{x,y,z,w\}$. Otherwise such a menu is impossible. Since $x\ne z$, the only conflicts are
\[
 (w=x\text{ and } y\ne x)\quad\text{or}\quad (z=y\text{ and } w\ne y).
\]
The labels are all in $R$, so on a common menu compatibility would select $(x,y)$ over $(z,w)$. A strict improvement therefore requires a conflict: an old incident arrow reverses. Neither the old nor the new allotment can be a bilateral trade: since $x\ne z$, either $x=y$ or $z=w$ makes both conflicts impossible.

\end{proof}

\paragraph{A reversed edge forces alternating reversals.}
Let $R$ be the set in Lemma~\ref{lem:earliest}, and choose an old cycle in the earliest changed round with at least one changed received house. Index its members cyclically $0,\ldots,k-1$, so the old edge is $j\to j+1$. Lemma~\ref{lem:earliest} gives $k\ge3$. Mark old edge $j$ if $b$ contains $j+1\to j$. Each agent who changes houses needs an adjacent mark, and adjacent marks are impossible: the intervening agent would receive her predecessor's house and give her own to her successor, a double reversal. Starting with a mark $j$, agent $j+1$ changes her house. Agent $j$ changes too: otherwise $j$ and $j+1$ would form a new bilateral trade, which Lemma~\ref{lem:earliest} rules out for $j+1$. The old predecessor $j-1$ must also change, since $b$ assigns house $j$ to $j+1$. Mark $j-1$ is forbidden by adjacency, so the change of agent $j-1$ forces mark $j-2$. Repeating this argument around the cycle rules out odd $k$ and forces exactly alternating marks for even $k$. Every agent on the cycle changes houses.

\paragraph{Four agents on a cycle still need two off-cycle agents in $R$.}
Only $k=4$ could give an even cycle with fewer than six agents present. Label its marked edges $0\to1$ and $2\to3$, so $b$ assigns houses 0 and 2 to agents 1 and 3. Agents 0 and 2 cannot take either occupied house. Of the remaining two old-cycle houses, receiving one's old successor's would form a forbidden bilateral trade; receiving one's old predecessor's would reverse an adjacent unmarked edge. Thus agents 0 and 2 must receive \emph{distinct} outside houses in $R$. Whether $k=4$ or $k\ge6$, we have $|R|\ge6$.

Choose any marked edge $i\to x$. At its tail the improvement reverses only the outgoing edge; at its head it reverses only the incoming edge. Having ruled out double reversals and bilateral trades, the three external labels specified in each one-sided comparison are distinct. The old received house is canonical top in $R$ for each endpoint. Hence each has at least five non-endowment houses weakly below that house: both reversals are active. This contradicts the absence of one active direction. Together with the witnesses of Section~\ref{sec:witness}, this proves the equivalence in Theorem~\ref{thm:pareto}.

\paragraph{Both maximal domains are genuine.}
If $n\le5$ the activity condition is impossible. If $n\ge6$, take three distinct external labels $x,y,z$. In a strict egocentric order rank house $x$ first and $z$ second. Put $(x,y)$ last in the $x$ block and $(z,x)$ first in the $z$ block; interchange these two adjacent allotments. Neither is bilateral. They cannot occur on the same rooted menu by the root equations in Lemma~\ref{lem:earliest}, so no menu choice or canonical ranking changes. The only cross-house inversion is an active outgoing reversal, not an incoming or double reversal. This produces a type in $\mathcal D_{\rm out}\setminus\mathcal D_{\rm in}$. Conversely, take distinct $x,y,w$, rank $x$ first and $y$ second, and interchange the adjacent options $(x,y)$ and $(y,w)$ across the two blocks. The only cross-house inversion is now an active incoming reversal. The two domains are therefore incomparable. Since each is feasible and every feasible domain is contained in one of them, this establishes both maximality and exhaustiveness. \hfill$\square$

\section{Owner-specific strict domains: the complete role criterion}\label{sec:hetero}
The common-domain assumption in Theorem~\ref{thm:pareto} forces every owner to have the same permissions, up to relabeling of their houses. An administrator might instead allow different recipient-sensitive types at different owners. Allowing opposite directions of reversal at different owners does not by itself prevent Pareto efficiency. The owners who can exercise the reversals must be able to fill distinct positions in the same changing trade. This section gives an exact criterion for such a product domain, for every market size.

\subsection{Which owners can fill a given role?}

Keep the strictness and full strict egocentric base of Section~\ref{sec:pe}, but relax commonness. For every owner $i$, fix her own allowed domain $\calD_i$, invariant under any permutation of the other owner--house pairs fixing $i$ and $h_i$. There need be no permutation taking $\calD_i$ to $\calD_j$ for different owners. The product allows all combinations of reports from these fixed owner-specific domains, each containing $\calE_i^{\mathrm{str}}$.

Recall the three reversal comparisons from Section~\ref{sec:pe}. Using the earlier abbreviation $(x,y)$ for receiving $h_x$ and giving $h_i$ to $y$, a reversal type for owner $i$ is $m$-active if there exists an $m$-owner set containing $i$ and all labels in the comparison, in which $x$ is the canonical best received house. Equivalently, $x$ ranks above $i$ and the other specified external labels, and at least $m-1$ non-endowment houses, including $h_x$ and the specified houses, rank weakly below $h_x$.

For a given owner, the following six permissions are possible. The external labels shown in each comparison are distinct.
\begin{description}
\item[$\mathsf D_3,\mathsf D_4$ (double).] A double reversal prefers $(y,x)$ to $(x,y)$ with $x\succ_q y,i$. Three owners including $i$ can accommodate this comparison. The $\mathsf D_4$ permission additionally requires one other non-endowment house distinct from $x,y$ and ranked below $x$, so four owners can be used.
\item[$\mathsf O_4,\mathsf O_6$ (outgoing).] A one-sided outgoing comparison prefers $(z,x)$ to $(x,y)$ with $x\succ_q y,z,i$. The four-owner permission requires just these labels; the six-owner permission additionally requires two other external houses ranked below $x$.
\item[$\mathsf I_4,\mathsf I_6$ (incoming).] A one-sided incoming comparison prefers $(y,w)$ to $(x,y)$ with $x\succ_q y,w,i$. As for outgoing reversals, the six-owner permission additionally needs two further lower-ranked external houses.
\end{description}
These definitions are $m$-activity of the same three comparison kinds as before. In particular $\mathsf O_6,\mathsf I_6$ use the earlier notion of active single reversals, and $\mathsf D_3$ uses the earlier double condition. A higher activity threshold may matter even if the comparison itself is possible on a smaller set of houses.

We now use the notation $\mathsf D_3,\mathsf D_4,\mathsf O_4,\mathsf I_4,\mathsf O_6,\mathsf I_6$ for sets of \emph{owner identities}: each contains the owners whose allowed domain admits at least one type with the indicated permission. Thus $\mathsf D_4\subseteq\mathsf D_3$, $\mathsf O_6\subseteq\mathsf O_4$, $\mathsf I_6\subseteq\mathsf I_4$. When $n<m$ every $m$-active role set is empty. A single owner can qualify for more than one role via the same or different reports. She cannot, however, fill multiple distinct positions in a permutation of houses. Table~\ref{tab:roles} records the total active owners used in the constructions of Section~\ref{sec:hetero}. In the four- and six-owner constructions, the remaining active owners are ordinary helpers: egocentric owners who retain their endowments under canonical TTC but join the alternative trades. The helpers impose no additional domain restriction: $m$-activity ensures $n\ge m$, and every owner's domain contains the full strict egocentric base.

\begin{table}[H]\centering
\caption{The three forbidden assignments of distinct owners to roles}\label{tab:roles}
\small
\begin{tabular}{lll}\toprule
Total active owners & Required role types & Ordinary helpers\\\midrule
3 & $\mathsf D_3,\mathsf D_3,\mathsf D_3$ & 0\\
4 & $\mathsf O_4,\mathsf I_4,\mathsf D_4$ & 1\\
6 & $\mathsf O_6,\mathsf O_6,\mathsf I_6,\mathsf I_6$ & 2\\\bottomrule
\end{tabular}
\end{table}

\begin{theorem}[Owner-specific Pareto domains]\label{thm:hetero}
Fix $n\ge2$. On a product of owner-specific, within-owner relabeling-invariant strict domains containing every strict egocentric preference, a deterministic individually rational, strategy-proof and Pareto-efficient rule exists if and only if every allowed type is compatible and none of the following assignments to distinct owner identities is possible:
\begin{enumerate}
\item three different owners in $\mathsf D_3$;
\item three different owners filling one role from each of $\mathsf O_4,\mathsf I_4,\mathsf D_4$;
\item four different owners filling two roles from $\mathsf O_6$ and two roles from $\mathsf I_6$.
\end{enumerate}
Whenever such a rule exists, it is unique and equals $\QTTC$. If all types are compatible but a forbidden role assignment exists, $\QTTC$ remains individually rational, strategy-proof and pairwise stable, but is not Pareto efficient.
\end{theorem}

The forbidden assignments in Table~\ref{tab:roles} have an elementary incidence interpretation. Regard each required role position as a vertex on one side of a bipartite graph and each owner as a vertex on the other; an edge says that the owner's domain admits a qualifying type. Under Hall's distinct representative criterion, the first obstruction occurs exactly when $|\mathsf D_3|\ge3$. The second occurs exactly when all three of $\mathsf O_4,\mathsf I_4,\mathsf D_4$ are nonempty, each pairwise union has at least two elements, and their total union has at least three elements. The third occurs exactly when
\[
 |\mathsf O_6|\ge2,\qquad |\mathsf I_6|\ge2,\qquad
                  |\mathsf O_6\cup\mathsf I_6|\ge4 .
\]
These are tests of distinct positions, not independent counts that can use one owner twice. When rankings are listed explicitly, role eligibility is found by checking the relevant pairs or triples of labels and counting lower-ranked houses in the canonical order. The compatibility test itself is still Proposition~\ref{prop:local}.

\subsection{Necessity of a forbidden assignment for a Pareto improvement}

The strict extension of Theorem~\ref{thm:max} (Corollary~\ref{cor:strict}) applies to owner-specific products, because every owner's full strict egocentric base remains available. Either there is an incompatible type and even pair efficiency is impossible, or the only candidate is $\QTTC$. We therefore analyze the latter rule on compatible types.

Suppose $b$ Pareto dominates $a=\QTTC$. Lemma~\ref{lem:earliest} applies without commonness. Let $R$ be the set of agents remaining at the earliest changed round. For each departing owner whose receipt changes, write $a[i]=(x,y)$ and $b[i]=(z,w)$, with $x\ne z$. The lemma gives that neither allotment is the endowment or bilateral, $x$ is her canonical top in $R$, and she reverses at least one old incident arrow. Reversing only the outgoing arrow ($w=x$) gives an outgoing-only role; reversing only the incoming arrow ($z=y$) gives an incoming-only role; reversing both gives a double role. For the one-sided cases, all three displayed external labels are distinct. These comparisons have the appropriate activity for any feasible size of owner set chosen from $R$ containing the specified labels, since $x$ is best in $R$.

\paragraph{Counting the reverse marks.}
Pick one old TTC cycle containing a changed receipt in this earliest round. Index its $k$ members cyclically as $0,\ldots,k-1$, so old arrows are $j\to j+1$ with indices modulo $k$. Since changed old self-loops or bilateral trades are impossible, $k\ge3$. Mark edge $e_j$ if $b$ includes the reverse arrow $j+1\to j$. By the root conflict in Lemma~\ref{lem:earliest}, at least one mark exists.

Whenever $e_j$ is marked, its old head $j+1$ changes receipt. Its old tail $j$ also changes: if $j$ kept receipt $j+1$, the new allotment of the changed head would be bilateral, which is impossible. Furthermore $j-1$ changes receipt because the house $h_j$ she previously received is now assigned to $j+1$. If a consecutive run of at least two unmarked edges precedes a mark $e_j$, the changed owner $j-1$ has neither adjacent edge marked, contradicting the conflict test. Thus all unmarked runs are isolated. Every member of the cycle is incident to a marked edge and hence every member changes.

Let $u$ be the number of unmarked edges. Each isolated unmarked edge creates an incoming-only vertex at its tail and an outgoing-only vertex at its head. Since no two unmarked edges are adjacent, these $2u$ endpoints are distinct. Every other vertex has two marked incident edges and is a double reverser. So this cycle contains exactly $u$ outgoing-only, $u$ incoming-only, and $k-2u$ double vertices, all separate identities, with $u\le\lfloor k/2\rfloor$.

\paragraph{The required sizes of remaining sets.}
\begin{itemize}
\item If $u=0$, all $k\ge3$ vertices have double reversals. Any three give distinct $\mathsf D_3$ roles.
\item If $u=1$, there is one outgoing-only, one incoming-only and at least one double vertex. Here $|R|\ge4$. The exceptional possibility $k=|R|=3$ cannot occur: taking marks $e_0,e_1$ and $e_2$ unmarked, the alternative receipts of owners 1 and 2 are $0,1$, so owner 0 must receive house 2, marking $e_2$ as well. Thus all three selected role owners have the required four-owner activity, yielding distinct $\mathsf O_4,\mathsf I_4,\mathsf D_4$ identities.
\item If $u\ge2$, at least two outgoing-only and two incoming-only owners are present. We must have $|R|\ge6$. For $k\ge6$ this is immediate; $k=3$ cannot have two isolated unmarked edges. For $k=4$, two unmarked edges force alternating marks, say $e_0,e_2$. In $b$ the heads 1 and 3 receive houses 0 and 2. The two tails 0 and 2 cannot receive those occupied houses; the only other old-cycle houses are their respective old successors and old predecessors. The former would give new bilateral trades and the latter would mark an unmarked edge. Two distinct houses outside the cycle are needed for them. For $k=5$, two isolated unmarked edges are, up to cyclic rotation, $e_2,e_4$, and marks $e_0,e_1,e_3$ force receipts of owners 1, 2 and 4 to be 0, 1 and 3. If exactly five owners are in $R$, the remaining houses are 2 and 4 for owners 0 and 3. Owner 0 cannot receive 4 without marking $e_4$; she must receive 2. Then owner 3 receives 4, a forbidden new bilateral with the changed owner 4. These cases prove the six-owner requirement, and the selected roles have the requisite six-owner activity.
\end{itemize}
This establishes that one of the three assignments in Theorem~\ref{thm:hetero} is necessary for a Pareto improvement. In contrast with the double-free, common-domain argument, consecutive marked edges are now allowed and produce double-reversal vertices. The unmarked gaps must still be isolated. One earliest changed cycle suffices for the proof, irrespective of what happens in other cycles or later rounds.

\subsection{Realizing each forbidden assignment}

Suppose one forbidden role assignment exists. We use a subset $S$ of three, four or six owners as indicated in Table~\ref{tab:roles}, with the qualifying role owners and, if needed, ordinary egocentric helpers. Every owner outside $S$ has a strict egocentric report ranking her own house first. For each role owner the qualifying type has an $m$-element candidate set containing the specified comparison labels and enough lower-ranked labels that the prescribed old receipt is best on that set. Apply a relabeling fixing only the role owner's own identity and house, mapping the candidate set onto $S$ and the comparison labels onto the specified allocations below. Map the remaining lower-ranked labels to the remaining members of $S$ and extend arbitrarily outside $S$. The resulting report is admissible for that owner. This construction does not transplant a report from one owner's domain to another. The product assumption permits the independently relabeled qualifying types for the respective identities simultaneously.

In each example the role owners form one intended old TTC cycle and each helper ranks her indicated new house in that old cycle first and her own house second, with all remaining houses below. If a role owner initially points outside $S$, the outside owners still exit on self-cycles. Each role owner ranks her intended cycle successor above every helper, so she never points to a helper while the intended cycle remains. Edges to outsiders or from helpers into the intended cycle cannot create another cycle involving role owners. The only possible cycle involving a role owner before the outsiders clear is the complete intended cycle. Once all outsiders and that cycle have cleared, every helper receives her own house. This ensures $a=\QTTC$ as specified, even when some role owner's global favorite was an outside house. The alternative $b$ permutes only the houses of $S$, leaving both components of every outsider's allotment unchanged.

\paragraph{Three double roles.}
This is the reversed triangle of Section~\ref{sec:witness}, now using qualifying types at three distinct owner-specific domains. Label the role owners $0,1,2$. Unlike the cycle notation of Section~\ref{sec:witness}, we now use receiving arrays, whose entries are the owner labels of the received houses:
\[
                     a=(1,2,0),\qquad b=(2,0,1).
\]
Each owner with old successor $x$ and predecessor $y$ has her double reversal $(y,x)\succ_i(x,y)$, and all strictly gain. The three-cycle construction itself is inherited from the common theorem; only the requirement that each of these three distinct identities admits a double type is new here.

\paragraph{A mixed four-owner obstruction.}
Let distinct role owners 0, 1 and 2 admit $\mathsf O_4,\mathsf D_4,\mathsf I_4$, respectively, and let owner 3 be an ordinary helper. Take
\[
                 a=(1,2,0,3),\qquad b=(3,0,1,2).
\]
The old assignment consists of a three-cycle and the helper's self-loop, whereas the new assignment is a four-cycle. To see exactly which changes are required, Table~\ref{tab:mixedfour} lists the full allotments, both receipt and recipient.

\begin{table}[htbp]\centering
\caption{Mixed four-owner obstruction: one outgoing, one double and one incoming role}\label{tab:mixedfour}
\small
\begin{tabular}{rlll}\toprule
Owner & Old allotment & New allotment & Role / gain\\\midrule
0 & $(1,2)$ & $(3,1)$ & Outgoing only\\
1 & $(2,0)$ & $(0,2)$ & Double\\
2 & $(0,1)$ & $(1,3)$ & Incoming only\\
3 & $(3,3)$ & $(2,0)$ & Ordinary: $h_2$ over $h_3$\\\bottomrule
\end{tabular}
\end{table}
Relabel each role type to the displayed comparison. In particular the double-role type at owner 1 needs not merely the two labels of her reversal, but one additional lower-ranked house. This explains the $\mathsf D_4$ activity requirement: all four owners are present in the active market, while the old receipt must be canonical best for owner 1. The ordinary helper ranks $h_2$ first and $h_3$ second. All four owners strictly improve. Thus a single double reverser can be harmful even when fewer than three owners admit double types, provided two other owners possess the respective single roles at the relevant activity.

\paragraph{Four single roles.}
Here the role assignment guarantees only two owners of each direction, rather than three of each as in Figure~\ref{fig:six}. Let owners 0, 1, 2, 3 admit $\mathsf O_6,\mathsf I_6,\mathsf O_6,\mathsf I_6$, respectively; owners 4 and 5 are egocentric helpers. Use receiving arrays
\[
                   a=(1,2,3,0,4,5),\qquad
                   b=(4,0,5,2,1,3).
\]
The old assignment has a four-cycle with two self-loops; the alternative has two three-cycles. Table~\ref{tab:fourroles} checks both sides of the allocations.

\begin{table}[htbp]\centering
\caption{Six-owner obstruction with four single-reversal roles and two helpers}\label{tab:fourroles}
\small
\begin{tabular}{rlll}\toprule
Owner & Old allotment & New allotment & Role / gain\\\midrule
0 & $(1,3)$ & $(4,1)$ & Outgoing only\\
1 & $(2,0)$ & $(0,4)$ & Incoming only\\
2 & $(3,1)$ & $(5,3)$ & Outgoing only\\
3 & $(0,2)$ & $(2,5)$ & Incoming only\\
4 & $(4,4)$ & $(1,0)$ & Ordinary: $h_1$ over $h_4$\\
5 & $(5,5)$ & $(3,2)$ & Ordinary: $h_3$ over $h_5$\\\bottomrule
\end{tabular}
\end{table}
Assign the qualifying roles as in the general relabeling construction. Helper 4 ranks $h_1$ first and $h_4$ second, and helper 5 ranks $h_3$ first and $h_5$ second. Everyone strictly gains. Table~\ref{tab:fourroles} gives the six-owner witness for the two-outgoing/two-incoming condition, including when all double types are excluded. For arbitrary $n$, six-owner activity and within-owner relabeling make this witness applicable on the active set; when double types are permitted, the other two forbidden role assignments also matter.

The three constructions show that each forbidden assignment makes $\QTTC$ fail ordinary Pareto efficiency. Corollary~\ref{cor:strict} precludes rescuing any such compatible product by a different deterministic individually rational and strategy-proof rule. Together with the necessity of role assignments in any improvement, this proves Theorem~\ref{thm:hetero}. \hfill$\square$

\subsection{Consequences of the role criterion}

The three obstructions are genuinely distinct. A compatible type permitting just one of the three comparison kinds can be constructed using the adjacent-swap argument in Section~\ref{sec:suff}. Choose a strict egocentric ranking with received house $x$ in its first block and the new received house $y$ or $z$ in its second block. Put the old nonbilateral option last within the first block and the desired new nonbilateral option first within the second. Swap these two adjacent allotments. Their conflicting root equations ensure that no rooted menu contains both, so this sole change in pairwise rankings preserves the maximizer of every rooted menu. Bilateral rankings are unchanged as well. The only cross-house inversion is the designated double, outgoing or incoming comparison. Choose $x$ globally top, so the indicated activity requirements are met whenever the number of agents suffices. Include the corresponding type, all its relabelings fixing its owner, and the full strict egocentric base of that owner.

In a three-owner market we can thus give a double role to each owner with no single role, inducing only the first obstruction. In a four-owner market give the respective pure roles of Table~\ref{tab:mixedfour} to three identities and keep the fourth ordinary; only the mixed obstruction is present. In a six-owner market give the pure roles of Table~\ref{tab:fourroles} to four different owners while keeping the two helpers ordinary; only the last obstruction is present. The same top-rank construction can distinguish the three obstruction patterns in larger markets, with all extra owners ordinary. Thus the three forbidden assignments are logically independent: each can arise without triggering either of the others.

Two useful special cases follow from the role criterion:
\begin{itemize}
\item Under common relabeling-invariant domains, any double reversal can be separately admitted at three owners when $n\ge3$, so no double type is allowed. For $n\le5$ the six-owner roles cannot arise; only the greatest $\mathcal D_0$ remains. For $n\ge6$, if both six-owner single roles are admitted then every owner qualifies for both and four distinct identities can fill the last obstruction. Conversely, if either direction is excluded the last obstruction is impossible. This recovers exactly the two incomparable maximal common domains in Theorem~\ref{thm:pareto}.
\item Under owner-specific relabeling-invariant domains without double reversals, only the two-outgoing/two-incoming assignment remains. For $n=6$ this yields exactly the distinct-role condition associated with Table~\ref{tab:fourroles}. At $n=6$, six-owner activity requires the old received house to be globally top in the canonical ranking; for $n>6$, it need only be top on a suitable six-owner set.
\end{itemize}
For general owner-specific domains, some double-reversal owners can be admitted safely; their combinations with other roles matter. There is no reason to force the same exclusion on each owner's permitted reports.

At $n=3$ this also increases the size of a largest feasible product. The counts in Section~\ref{sec:counts} give 52 compatible strict types at each owner, of which four have a double reversal. At $n=3$, only the first obstruction can occur. To avoid it, at least one owner's set must omit all four double types. The other two may each admit the full 52 types. Hence there are exactly three maximal owner-specific invariant products, distinguished by which owner excludes the four double types. Each maximal product contains
\[
             52^2\cdot48=129{,}792
\]
type profiles. The greatest common domain has $48^3=110{,}592$ profiles. The increase is achieved by relaxing symmetry across owners without changing the rule or the ordinal house-ranking breadth. No greatest owner-specific product exists even for three owners. For $n\ge4$, the role test characterizes admissibility directly without an enumeration of maximal heterogeneous products.

\section{How large are the domains?}\label{sec:counts}

\subsection{Counting the strict types}
With three agents, consider agent 1 and write the five allotments as in Figure~\ref{fig:three}:
\[
 O=(h_1,1),\quad A=(h_2,2),\quad B=(h_2,3),\quad
 C=(h_3,3),\quad D=(h_3,2).
\]
The complete rooted-menu list is
\[
 \{O\},\quad\{O,A\},\quad\{O,C\},\quad
 \{O,A,C\},\quad\{O,A,D\},\quad\{O,B,C\}.
\]
The first three are automatically consistent with any canonical ranking. For a strict type, compatibility is equivalent to selecting the same top received house in the last three full-house menus.

If $O$ is top of $\{O,A,C\}$, then it must also be top in the other two full menus. Therefore $O$ is the global top, and the other four allotments can be ordered arbitrarily: there are $4!=24$ such rankings.

If $A$ is top of $\{O,A,C\}$, then the top of the second full menu must be $A$ and the top of the third must be $B$. The exact restrictions are
\[
 A\succ C,O,D,\qquad B\succ C,O.
\]
There is no condition on $B$ relative to $D$. To count rankings, delete $D$ momentarily. The first two positions are occupied by $A,B$ in either order and the last two by $C,O$ in either order. Insert $D$ into a position below $A$: four choices if $A$ precedes $B$ and three if $B$ precedes $A$. With the two orders of $C,O$ this gives $2(4+3)=14$. The case with $C$ top of the bilateral menu has 14 symmetric rankings. There are therefore $24+14+14=52$ strict compatible types. For contrast, $3!\,(2!)^2=24$ are strict egocentric types.

Compatibility strictly expands the egocentric domain also for every $n\ge3$. To construct a type, choose distinct $x,y\ne i$. Rank $(h_x,x)$ globally first, every other allotment receiving $h_x$ above $O_i$, and rank one allotment $(h_y,x)$ above $O_i$ but below $(h_x,x)$. Rank all other non-$h_x$ allotments below $O_i$, completing all comparisons strictly. The canonical ranking has $h_x$ first and own house second. A menu containing $(h_y,x)$ must also contain $(h_x,x)$. Thus the favorite received house is $h_x$ if present and otherwise $h_i$, as required. Yet the type's comparison of $h_y$ with its endowment depends on who receives $h_i$. For $n=2$ there are only two feasible allotments and all strict preferences are egocentric.

\subsection{Four preferences distinguish the two efficiency requirements at three agents}
With three agents, Theorem~\ref{thm:pareto} excludes precisely the double-reversal types from the 52 compatible rankings. When $A$ is the top bilateral option, a double reversal requires $D\succ B$; when $C$ is top, the symmetric test requires $B\succ D$. With the menu inequalities just derived, this gives exactly four excluded rankings:

\[
 \begin{array}{ll}
 A\succ D\succ B\succ O\succ C,& A\succ D\succ B\succ C\succ O,\\
 C\succ B\succ D\succ O\succ A,& C\succ B\succ D\succ A\succ O .
 \end{array}
\]

Thus the greatest Pareto domain has 48 types per agent. Recalling the three-agent cycle of Section~\ref{sec:witness}, take the type $A\succ D\succ B\succ O\succ C$ for agent 1 and its cyclic relabelings for agents 2 and 3. Their canonical tops are $h_2,h_3,h_1$, respectively. Both allocations in the following table are feasible and the reversal strictly improves every allotment:
\begin{center}
\begin{tabular}{ccc}
\toprule
Agent & $\QTTC$: $(h_2,h_3,h_1)$ & Reversal: $(h_3,h_1,h_2)$\\
\midrule
1 & $(h_2,3)$ & $(h_3,2)$\\
2 & $(h_3,1)$ & $(h_1,3)$\\
3 & $(h_1,2)$ & $(h_2,1)$\\
\bottomrule
\end{tabular}
\end{center}
Each agent receives her local $B$ in $\QTTC$ and her local $D$ in the reversal. No bilateral swap benefits both participants, by Theorem~\ref{thm:max}.

\subsection{Computational checks}
Theorems~\ref{thm:max}, \ref{thm:pareto} and \ref{thm:hetero} and the three-agent counts above are analytical results. The numerical checks in this subsection concern the compatible and common-domain results in Theorems~\ref{thm:max} and \ref{thm:pareto}. To illustrate and check the menu geometry, we enumerate the complete strict house-report profiles for $n=3,4$ and all possible reports of a focal agent in each profile. For $n=5$, we sample 200 other-agent report profiles and test all 120 focal reports for each, yielding 24,000 TTC calls. All examined individual menus match Lemma~\ref{lem:menu}. We also enumerate compatible strict allotment rankings by counting linear extensions of the constraints in \eqref{eq:compat}, once for each canonical bilateral order up to relabeling. Table~\ref{tab:counts} shows the counts. The pair-efficient domain is about 81 times the egocentric domain at $n=4$ and more than 500,000 times at $n=5$. The overall share of compatible types excluded by common Pareto efficiency falls from 7.7 percent at $n=3$ to 0.115 percent at $n=5$. These totals are dominated by autarkic types that rank $O_i$ globally first. All $((n-1)^2)!$ strict rankings of the remaining allotments are then compatible and Pareto-admissible; such types account for 86.3 percent of compatible types at $n=4$ and 99.5 percent at $n=5$. Among strict egocentric types the corresponding count is $((n-1)!)^n$. Excluding autarkic types from both domains, their size ratios are still about 14.8 and 3,261, respectively. More importantly, the share of non-autarkic compatible types excluded by common Pareto efficiency is 14.3 percent at $n=3$, 26.1 percent at $n=4$, and 23.3 percent at $n=5$. Thus the fall in the overall exclusion share reflects the growing weight of autarkic types, rather than a comparable weakening of the restriction among non-autarkic types. For $n=3$, an independent direct full enumeration of all $52^3=140{,}608$ compatible strict profiles yields no individually irrational allocation or beneficial bilateral swap, and 16 Pareto domination pairs (all reversals of three-cycles). On the 48-type subdomain none remain. The accompanying replication scripts are provided in the ancillary files.

The Pareto column in Table~\ref{tab:counts} adds the no-double-reversal conditions to the compatible-type partial order and counts its linear extensions. Separately, fixing an old cycle and enumerating alternative permutations through $n=8$ verifies the alternating-edge implication of Section~\ref{sec:suff}: below six agents no changed cycle survives the menu test without a double reversal.

\begin{table}[H]
\centering
\caption{Strict rankings available to a fixed agent for $n\le5$. The Pareto and Pair-efficient columns report the sizes of the greatest common Pareto domain and the maximum pair-efficient domain, respectively.}
\label{tab:counts}\small
\begin{tabular}{r r r r r}\toprule
$n$ & Egocentric & Pareto & Pair-efficient & All strict\\\midrule
2 & 2 & 2 & 2 & 2\\
3 & 24 & 48 & 52 & 120\\
4 & 5,184 & 405,504 & 420,528 & 3,628,800\\
5 & 39,813,120 & 21,002,474,668,032 & 21,026,640,390,912 & 355,687,428,096,000\\
\bottomrule\end{tabular}
\end{table}

\section{Conclusion}
Under limited recipient externalities, strategically feasible preferences need not rank all allotments by received house. What matters for bilateral efficiency is agreement on menus the mechanism can actually offer. Pareto efficiency asks an additional question: can the participants jointly prefer another permutation of houses? Beyond five agents, the answer cannot be certified by a single most permissive common list of types. Two individually admissible classes become mutually incompatible when their preferred changes meet on alternating sides of the same trades. With owner-specific invariant strict domains, the exact condition instead tests three small assignments of distinct owners to reversal roles, including the mixed four-owner obstruction. This unifies the common-domain classification and the double-free owner-specific case.

The distinction lies in the admissible preference domains: canonical TTC is the only admissible rule on each feasible domain considered here. The Pareto classification covers owner-specific domains only with within-owner relabeling invariance, independent product reports, strict preferences and the full strict egocentric base. Without within-owner invariance a qualifying reversal may not be placeable on the required active houses; without product independence the qualifying reports need not coexist; with indifference a changed allotment need not be a strict improvement. Those cases remain open, as do stronger coalition and core requirements.

\section*{Declaration of generative AI use}
Generative AI tools assisted with English-language editing, literature discovery, and final-stage stress testing and correctness checks of the theoretical analysis. The author independently reconstructed and checked all mathematical arguments and proofs reported in the manuscript, verified all citations and computational outputs, and takes full responsibility for the manuscript’s content. The tools used were OpenAI ChatGPT and Codex, and Google Gemini.

\makeatletter
\renewcommand{\@biblabel}[1]{}
\makeatother

\appendix

\section{Sufficiency and base uniqueness}
\subsection{Existence on the compatible domain}
We prove sufficiency in Theorem~\ref{thm:max}. Fix a profile of reports of agents other than $i$ and apply the canonical ranking mapping. By Lemma~\ref{lem:menu}, the set of TTC allotments attainable by a house report of $i$ is a rooted menu. All strict house reports are possible through egocentric preference reports. Compatibility says that the canonical truthful report attains $i$'s unique best allotment on this menu. Since every report in her domain maps into some strict house ranking, no misreport can give a better allotment. Moreover the menu contains $O_i$. Thus $\QTTC$ is strategy-proof and individually rational.

We establish the stronger pairwise stability property. Suppose two agents could both strictly improve by swapping their assigned houses. Choose one, $i$, removed by TTC no later than the other, $j$. Write $a$ for the TTC allocation and $b$ for the proposed swap. Both $a_i$ and $a_j$ are available in the round in which $i$ trades, and $q_i$ ranks $a_i$ highest among all the houses then available.

If $b_i=h_i$, the new allotment is $O_i$ and $i$ cannot strictly benefit by individual rationality. Thus assume $b_i=a_j\ne h_i$.
\begin{itemize}
\item If $a_i\ne h_i$, the original recipient $y=a^{-1}(h_i)$ is unchanged by the swap, since neither $a_i$ nor $a_j$ equals $h_i$. This recipient belongs to $i$'s TTC cycle, so $h_y$ is available at that round. Construct the rooted menu with root $y$ and the set of labels of $a_i,a_j,h_y$ (removing duplications). It contains both of $i$'s allotments $a[i],b[i]$, with the same recipient $y$. It also contains the bilateral root allotment and $O_i$. All these houses are available at $i$'s removal round. The canonical ranking selects $a_i$, so by compatibility the unique best allotment is $a[i]$. No improvement is possible.
\item If $a_i=h_i$, agent $i$ forms a singleton cycle. The new allotment is $(a_j,j)$ since $j$ receives $h_i$. Both $a_j$ and $h_j$ were available at $i$'s removal round. Construct a rooted menu with root $j$ and these available non-endowment houses (again removing duplications), as well as $O_i$. The canonical ranking selects $h_i$, and compatibility makes $O_i$ the unique best allotment on this menu. The proposed swap cannot make $i$ strictly better off.
\end{itemize}
In either case one participant cannot benefit, contradicting the assumed two strict improvements. This proves pairwise stability, and hence pair efficiency.

\subsection{A conflict-cycle lemma and base uniqueness}
The following argument adapts Klaus (2025, Theorem 1 and Appendix A).

\begin{lemma}[Uniqueness given fixed allotments]\label{lem:conflict}
Consider a product domain in which the reports of some agents are fixed, and every other agent has a domain consisting of egocentric preferences and containing all strict egocentric preferences. Let two rules $f,g$ satisfy individual rationality, strategy-proofness and pair efficiency on this domain. If the rules agree on the complete allotments of the fixed agents at every profile, they agree on the entire allocation at every profile.
\end{lemma}
\begin{proof}
Suppose there is a conflict profile, with distinct allocations $a=f(\succeq)$ and $b=g(\succeq)$. Call the agents whose reports are not fixed ordinary. Of all conflict profiles on the subdomain choose one minimizing the sum, over ordinary agents, of the numbers of acceptable houses (including endowments), where a house is acceptable if it is weakly above the endowment in the strict house order.

Consider any agent $i$ receiving different houses at this conflict profile. She is an ordinary agent. Without loss of generality she prefers $a_i$ to $b_i$ in her house ranking. By individual rationality both are acceptable. Replace her report by a strict demand-lexicographic preference ranking $a_i$ first, $h_i$ second, and all other houses below. Rule $f$ must still give her $a_i$, since reporting the original preference obtains that top house. Rule $g$ cannot give her $a_i$ after the change, because that would give the original true type a profitable misreport. Individual rationality for the changed report requires $g$ to give $h_i$. This is still a conflict profile, so minimality implies that $i$'s original house order already had only one acceptable non-endowment house, namely $a_i$. Then $b_i=h_i$. The symmetric conclusion holds for those preferring $b$.

Define $I_a$ as the set of agents preferring their received house in $a$ to that in $b$, and $I_b$ symmetrically. Everyone else receives the same house in both allocations. These common houses cannot include endowments of members of $I_a$ or $I_b$, because each such owner receives her own in one allocation. At $a$, agents in $I_b$ keep their endowments, so $I_a$ trades its own endowments among itself. Symmetrically, $I_b$ trades within itself at $b$. Since both rules satisfy the three axioms, by symmetry we may assume $I_a$ is nonempty. Choose a nontrivial cycle $i_1,\ldots,i_\ell$ contained in $I_a$, $\ell\ge2$, with
\[
 a_{i_t}=h_{i_{t+1}}\quad(t\text{ modulo }\ell),\qquad
 b_{i_t}=h_{i_t}.
\]
Every member of this cycle is ordinary, and her only acceptable non-endowment house is her successor's.

To prepare a bilateral swap that does not harm a third agent, change the cycle members' secondary preferences one at a time to strict demand-lexicographic reports whose recipient orders rank the other cycle members from best to worst in the order $i_1,\ldots,i_\ell$ (omitting themselves), followed by all outside agents in any strict order. Keep their house orders fixed. Strategy-proofness of the rule assigning $a$ forces each changed agent to continue receiving her successor's house: it is the best house and is obtainable by the previous report. For the rule assigning $b$, strategy-proofness for her preceding report forbids giving her the successor's house; individual rationality forces her to keep her own. Under these two rules the rest of the cycle must continue to trade or retain their endowments respectively, because each cycle member accepts only her own and her successor's houses. One successor assignment propagates forward and one endowment assignment propagates backward around the cycle. The two cycle allocations therefore persist after every recipient preference change.

Finally change the last cycle member $i_\ell$ to a demand order ranking
\[
 h_{i_1}\succ h_{i_2}\succ \cdots\succ h_{i_\ell}\succ
 \text{all outside houses},
\]
keeping her secondary preference fixed. Consider the outcome under the rule that previously kept the cycle's endowments (the $b$-rule). It cannot give $i_\ell$ the house $h_{i_1}$, since that would be a profitable misreport for her preceding type. By individual rationality it gives some $h_{i_s}$ with $2\le s\le\ell$. All cycle members receive houses from the cycle by individual rationality, so their houses are exhausted by the cycle members.

If $s=\ell$, every cycle member retains her own house. Swapping the assignments of $i_{\ell-1}$ and $i_\ell$ strictly improves both, without changing any other agent's allotment. Otherwise, bijectivity and acceptance of only one's own or successor's house imply that the first $s-1$ agents retain their own, agents $i_s,\ldots,i_{\ell-1}$ receive their successors' houses, and $i_\ell$ receives $h_{i_s}$. In the resulting allocation, swap the houses assigned to $i_{s-1}$ and $i_\ell$:
\begin{center}
\begin{tabular}{lll}
\toprule
Agent & Before the swap & After the swap\\
\midrule
$i_{s-1}$ & $h_{i_{s-1}}$ & $h_{i_s}$\\
$i_\ell$ & $h_{i_s}$ & $h_{i_{s-1}}$\\
$i_s$ (received house) & $h_{i_{s+1}}$ & $h_{i_{s+1}}$\\
$i_s$ (own-house recipient) & $i_\ell$ & $i_{s-1}$\\
\bottomrule
\end{tabular}
\end{center}
The two swapping agents strictly improve their received houses. The only other agent whose allotment changes is $i_s$; she receives the same house, and prefers her endowment's new recipient $i_{s-1}$ to $i_\ell$ by the chosen secondary order. Every other allotment, including those of the fixed non-egocentric agents, is unchanged. Both cases violate pair efficiency. This contradiction proves equality of the two rules.
\end{proof}

Taking the fixed set to be empty proves that any admissible rule equals ordinary TTC on the full egocentric product or on the strict egocentric product. Indeed, ordinary TTC satisfies the three axioms by the preceding sufficiency argument. This also recovers the base characterization of Klaus (2025, Theorem 3 in Appendix A) with exactly the axioms used here.

\section{Necessity: a new type must pass every menu test}
\subsection{Forcing the complete allotment}\label{sec:forced}
Let $f$ satisfy individual rationality, strategy-proofness and pair efficiency on a product domain containing $\prod_i\calE_i$ (or $\prod_i\calE_i^{\mathrm{str}}$ in the strict-only case). On the corresponding ordinary egocentric subdomain, $f$ is ordinary TTC by Lemma~\ref{lem:conflict} with the fixed set empty.

Fix other agents at ordinary egocentric reports and let $i$ report a possibly non-egocentric preference in $\calU_i$ admitted to her domain. Varying $i$ over the ordinary reports gives exactly one rooted menu $\calM_i(S,r)$ by Lemma~\ref{lem:menu}. We first show that $f$ at the new report must give $i$ an allotment from this menu.

Suppose $f$ gives $i$ the allotment $(h_x,y)$ outside the menu. There are two possibilities. If $x\notin S$, choose an ordinary strict egocentric preference ranking $h_x$ as the best house. At that ordinary report $f$ cannot assign $h_x$ to $i$, because $f$ is TTC on the ordinary subdomain; but reporting the new type would give her the top house. This contradicts strategy-proofness. If $x\in S$ but $y\ne r(x)$, choose an ordinary egocentric report ranking $h_x$ first, and ranking recipient $y$ strictly above $r(x)$ within the allotments receiving $h_x$. At that ordinary report $f$ selects $(h_x,r(x))$. Reporting the new type would produce a strictly preferred recipient without changing the received house, again contradicting strategy-proofness.

Thus the allotment must belong to the rooted menu. Every menu option is attainable through an ordinary report; strategy-proofness for the new type itself therefore forces its unique best allotment. This conclusion determines both the demand house and the supply recipient for any rule satisfying the axioms. The recipient argument is why richness of the ordinary secondary preferences matters.

\subsection{Changing one root at a time}\label{sec:rootchange}
We now show that the best received house in any rooted menu must match the canonical ranking of the new preference, by constructing a path of ordinary-agent reports. Hold fixed the new preference of $i$. Fix a nonempty subset $S\subseteq N\setminus\{i\}$ and a target root map $r$, and let $R=r(S)$ denote the set of designated roots.

Give each agent outside $S\cup\{i\}$ an ordinary report ranking her endowment first. Give each root $y\in R$ a strict house order ranking $h_i$ first, own house $h_y$ second, and all others below. Each nonroot $x\in S\setminus R$ reports
\begin{equation}
 h_i\succ h_{r(x)}\succ h_x\succ\text{all other houses}.
 \label{eq:before}
\end{equation}
Choose strict secondary recipient orders arbitrarily. At this initial profile all the agents in $S$ point to $i$ and the induced menu comprises all the bilateral options, with $O_i$. By the preceding argument, $f$ selects the unique best allotment for the new type, with received house given by the canonical ranking restricted to these houses.

Next vary the nonroot agents one at a time. When changing the report of $x$, replace only \eqref{eq:before} with
\begin{equation}
 h_{r(x)}\succ h_i\succ h_x\succ\text{all other houses}.
 \label{eq:after}
\end{equation}
Keep her secondary recipient ordering fixed. Every other first choice remains unchanged. Since $x$ is not a designated root, no other agent points to $x$. Only one menu option for $i$ changes: $(h_x,x)$ is replaced by $(h_x,r(x))$. All the other options are identical.

The critical fact is that, at either endpoint of this report change, $x$ receives a house strictly better than her endowment if and only if $i$ receives $h_x$. Indeed, consider first the case in which $i$ receives $h_x$. Before the change, the forced recipient of $h_i$ is $x$, who gets $h_i$. After the change, $r(x)$ receives $h_i$, and $x$ can no longer retain $h_x$; individual rationality then requires $x$ to receive $h_{r(x)}$. Both houses are acceptable and strictly preferred to $h_x$ for both reports.

Conversely, if $i$ does not receive $h_x$, the forced recipient of $h_i$ in the menu is not $x$. Agent $x$ also cannot receive $h_{r(x)}$. To verify this, let $y=r(x)$. If $y$ does not receive $h_i$, individual rationality for $y$ forces her to retain $h_y$. If $y$ receives $h_i$ because $i$ selected $h_y$, then house $h_y$ is already assigned to $i$. The only other possibility for $y$ to receive $h_i$ is that $i$ selected some different nonroot $z$ pointing to $y$. Since $z$ loses her endowment to $i$, $y$ receives $h_i$, and under either \eqref{eq:before} or \eqref{eq:after} the only acceptable houses for $z$ are $h_i,h_y,h_z$, individual rationality forces $z$ to receive $h_y$. Thus $x$ cannot obtain either acceptable non-endowment house. She keeps $h_x$.

It follows that if the selection of $h_x$ changes between the two reports, agent $x$ can profit by reporting the endpoint that gives her a non-endowment house when her true report is the endpoint that leaves her with her own. This violates strategy-proofness. Hence $h_x$ is chosen at both endpoints or at neither. In the latter case the unique best alternative for $i$ must be the same in the unchanged portion of her menu. Therefore the selected received house is unchanged in every step. Once all nonroots have changed their report, the menu is precisely $\calM_i(S,r)$, so the selected received house must still be the canonical top. Since the rooted menu was arbitrary, the new type satisfies \eqref{eq:compat}. This proves necessity for each individual added type.

\begin{figure}[H]
\centering
\includegraphics[width=.76\linewidth]{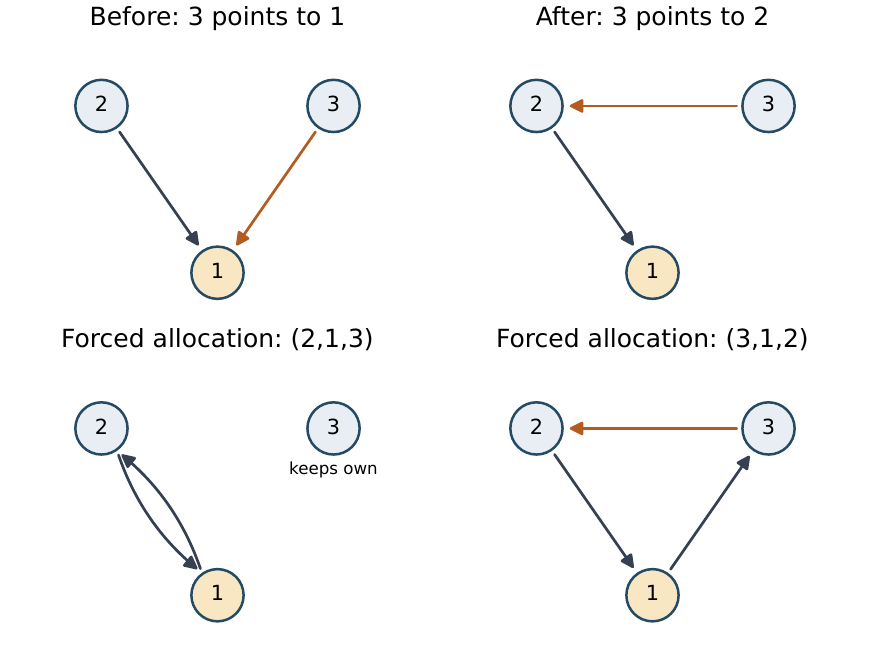}
\caption{A root change can induce an ordinary agent's manipulation. Top: the auxiliary menus before and after agent 3 changes report. Bottom: the allocations (houses identified by owner) forced by the exceptional agent's unique menu choices $A$ and $D$. Agent 3 trades only after the change.}
\label{fig:migration}
\end{figure}

\paragraph{A three-agent witness.}
Using the notation in Figure~\ref{fig:three}, suppose agent 1 has the strict ranking $D\succ A\succ B\succ C\succ O$. Her canonical top is $h_2$. At the initial profile where both other agents prefer $h_1$ first, menu $\{O,A,C\}$ makes $A$ her best allotment, and the forced allocation is $(h_2,h_1,h_3)$. Give agent 3 the ordinary house ranking $h_1\succ h_2\succ h_3$. If agent 3 changes her report to $h_2\succ h_1\succ h_3$, the menu changes to $\{O,A,D\}$ and its best allotment is $D$. This forces allocation $(h_3,h_1,h_2)$. Agent 3 obtains $h_2$ instead of $h_3$, strictly beneficial under her original report. Thus admitting agent 1's type makes the axioms impossible, even if all other agents are ordinary types. Figure~\ref{fig:migration} traces the report change and the implied allocation.

\section{Uniqueness on the entire compatible domain}
Having determined the maximum domain, we still need to prove that the complete allocation is unique on profiles with more than one non-egocentric agent. For $n\ge4$, fixing the allotments of some agents need not determine every other assignment.

Let $f$ be any rule satisfying the three axioms on domains $\calE_i\subseteq\calD_i\subseteq\calD_i^*$, and let $g=\QTTC$. We prove equality by induction on the number of non-egocentric reports. At zero such reports, equality holds by Lemma~\ref{lem:conflict} with the fixed set empty. Suppose equality holds at every profile with at most $k-1$ non-egocentric reports. Fix a profile with $k$ such reports. For each non-egocentric $i$, vary her report over all egocentric reports while holding the others fixed. By induction, every resulting allocation agrees with $g$. Thus the menu of allotments available to $i$ by ordinary reports is exactly the rooted TTC menu. The argument of Section~\ref{sec:forced} applies verbatim: if her actual allotment under $f$ were outside the menu, an egocentric type could gain by reporting her new type, and if within the menu, strategy-proofness forces the unique best allotment. Her compatibility means it equals $g$'s allotment. This pins down the complete allotment of every non-egocentric agent at every profile with $k$ such agents.

The conflict-cycle lemma (Lemma~\ref{lem:conflict}) now applies on the subdomain with these $k$ exceptional reports fixed: the two rules agree on each of their complete allotments at every profile in this subdomain. It follows that the allocations coincide everywhere on this subdomain. This completes the induction and the proof of Theorem~\ref{thm:max}. \hfill$\square$

\begin{proof}[Proof of Corollary~\ref{cor:strict}]
The sufficiency and necessity proofs use only strict egocentric reports to implement every house ranking and each required recipient comparison. Lemma~\ref{lem:conflict} gives base uniqueness on the strict egocentric product and applies unchanged at each induction step, because all report changes use strict demand-lexicographic reports. The argument thus does not require the availability of weak egocentric reports.
\end{proof}

\clearpage
\section{Notation}\label{app:notation}
\noindent The following table collects the main objects; notation local to particular proofs is defined where it is used.

\begin{center}
\small\setstretch{1.0}
\begin{tabular}{@{}p{.29\linewidth}p{.66\linewidth}@{}}
\toprule
Symbol & Meaning \\
\midrule
$n,N,H,h_i$ & Market size, agents, distinct houses, owner $i$'s endowment (Section 2).\\
$a,a_i,a^{-1}(h_i),a[i]$ & Feasible assignment, house received by $i$, recipient of $i$'s endowment, and complete allotment (Section 2).\\
$O_i,X_i$ & Retaining the endowment and the set of feasible complete allotments for $i$ (Section 2).\\
$\succeq_i,\succ_i,\sim_i$ & Allotment preference, strict preference, and indifference for $i$ (Section 2).\\
$\succeq,\calD_i,f$ & Preference profile, allowed preference domain of $i$, and deterministic allocation rule (Section 2).\\
$\calE_i,\calE_i^{\mathrm{str}}$ & Egocentric and strictly egocentric preference domains, respectively (Section 2).\\
$S,r,\calM_i(S,r)$ & External owner set in a focal owner's rooted menu, its idempotent root map, and the complete menu (Section 3.1).\\
$\calU_i,B_i(x),q_i$ & Unique-menu-favorite preference class, bilateral allotment with $x$, canonical strict house ranking (Section 3.2).\\
$\calD_i^*,\QTTC$ & Greatest compatible domain in the class of Theorem~\ref{thm:max}; TTC applied to the canonical rankings (Section 3.2).\\
$(x,y),x\succ_q y$ & Abbreviation for receiving $h_x$ and giving $h_i$ to $y$; the canonical house comparison (Section 4).\\
$\calD_0,\calD_{\rm out},\calD_{\rm in}$ & Strict compatible types without double reversals, and the subclasses permitting only outgoing or only incoming active single reversals (Section 4).\\
$R,k,u$ & Remaining agents at the first changed TTC round, length of the chosen old cycle, number of its unmarked edges (Sections 4.2, 5.2).\\
$\mathsf D_3,\mathsf D_4$ & Double-reversal eligibility at three- or four-owner activity; also the sets of owners admitting such types (Section 5.1).\\
$\mathsf O_4,\mathsf O_6,\mathsf I_4,\mathsf I_6$ & Outgoing/incoming single-reversal eligibility at four- or six-owner activity, and corresponding owner sets (Section 5.1).\\
\bottomrule
\end{tabular}
\end{center}


\begin{thebibliography}{12}
\bibitem{ekici} Ekici, \"O. (2024). Pair-efficient reallocation of indivisible objects. \emph{Theoretical Economics}, 19(2), 551--564.
\bibitem{es} Ekici, \"O., and J. Sethuraman (2024). Characterizing the TTC rule via pair-efficiency: A short proof. \emph{Economics Letters}, 234, 111459.
\bibitem{ft} Fonseca-Mairena, M. H., and M. Triossi (2022). Incentives and implementation in allocation problems with externalities. \emph{Journal of Mathematical Economics}, 99, 102613.
\bibitem{gt} Goel, S., and Y. Tamura (2026). TTC domains. Working paper, \href{https://arxiv.org/pdf/2501.15422}{arXiv:2501.15422v5}, November 17, 2026.
\bibitem{ght} Gonczarowski, Y. A., O. Heffetz, and C. Thomas (2023, revised 2026). Strategyproofness-exposing descriptions of matching mechanisms. NBER Working Paper 31506; \href{https://arxiv.org/pdf/2209.13148}{arXiv:2209.13148v4}, September 2026.
\bibitem{hp} Hong, M., and J. Park (2022). Core and top trading cycles in a market with indivisible goods and externalities. \emph{Journal of Mathematical Economics}, 100, 102627.
\bibitem{klaus} Klaus, B. (2025). Characterizing the top trading cycles rule for housing markets with lexicographic preferences when externalities are limited. \emph{Social Choice and Welfare}, 65, 1--26. \href{https://doi.org/10.1007/s00355-024-01556-9}{doi:10.1007/s00355-024-01556-9}.
\bibitem{km} Klaus, B., and C. Meo (2023). The core for housing markets with limited externalities. \emph{Economic Theory}, 76, 779--811.
\bibitem{ma} Ma, J. (1994). Strategy-proofness and the strict core in a market with indivisibilities. \emph{International Journal of Game Theory}, 23, 75--83.
\bibitem{roth} Roth, A. E. (1982). Incentive compatibility in a market with indivisible goods. \emph{Economics Letters}, 9(2), 127--132.
\bibitem{rp} Roth, A. E., and A. Postlewaite (1977). Weak versus strong domination in a market with indivisible goods. \emph{Journal of Mathematical Economics}, 4(2), 131--137.
\bibitem{ss} Shapley, L., and H. Scarf (1974). On cores and indivisibility. \emph{Journal of Mathematical Economics}, 1(1), 23--37.
\end{thebibliography}
\end{document}